\documentclass{article}
\usepackage{spconf,amsmath,graphicx,hyperref}
\usepackage{stfloats} 
\usepackage{amssymb} 
\usepackage{bm} 
\usepackage{multirow} 
\usepackage{makecell} 
\usepackage{booktabs} 
\usepackage{caption}
\usepackage{eso-pic}

\def\dcp{{$\Delta$cp}}

\title{RAPTORS: Overlap-aware Speech-augmented Language Modeling for Speaker Diarization and Recognition via Overlap Event Vector}

\name{
    Jhih-Rong Guo$^{1}$,
    Bi-Cheng Yan$^{1}$,
    Tien-Hong Lo$^{1}$,
    Jeih-weih Hung$^{2}$,
    Berlin Chen$^{1}$
}
\address{
    $^{1}$National Taiwan Normal University, Taiwan
    \\
    $^{2}$National Chi Nan University, Taiwan
}
\ninept
\begin{document}
\AddToShipoutPictureFG*{\AtPageLowerLeft{%
  \raisebox{0.4in}[0pt][0pt]{\makebox[\paperwidth][c]{%
    \parbox{7in}{\centering\scriptsize
      This work has been submitted to the IEEE for possible publication.
      Copyright may be transferred without notice, after which this version
      may no longer be accessible.}}}}}
\maketitle

\begin{abstract}
Speaker diarization and recognition (SDR) aims to jointly determine '\textbf{who spoke when and what was said},' figuring prominently in conversational speech. Recent advances in large language models (LLMs) have catalyzed the development of unified speech-language models (SLMs), recasting SDR into next-word prediction. Despite impressive progress, the performance of SLM-based SDR models remains capped in overlapping regions, resulting in degraded transcription quality and diarization accuracy. To this end, we propose RAPTORS (\textbf{R}obust \textbf{A}coustic \textbf{P}rompting for \textbf{T}emporal \textbf{O}verlap-aware \textbf{R}ecognition with \textbf{S}LMs), a novel SLM-based SDR system augmenting the backbone LLM with overlap acoustic cues. To seamlessly integrate with any off-the-shelf overlapping speech detector, we introduce an overlap event vector for adapting speech representations in overlapped regions. Furthermore, a perturbation training strategy is devised to bolster model robustness against potential detection errors. Experiments on AMI-SDM and AliMeeting across performance levels of overlapping speech detectors demonstrate the superiority of RAPTORS over several cutting-edge baselines.
\end{abstract}


\section{Introduction}
Conversational interaction in multi-speaker scenarios frequently involves overlapping speech, rapid turn-taking, and diverse acoustic conditions, rendering reliable speaker attribution and automatic speech recognition (ASR) particularly challenging.
In response to these challenges, speaker diarization and recognition (SDR) has garnered significant attention across the research communities of both natural language processing and speech technologies, serving as a unified task to determine "\textbf{who spoke when and what was said}."

Existing literature on SDR can be broadly categorized into three research strands, namely cascaded frameworks, speaker-attributed ASR systems, and unified speech-language models (SLMs). As a pioneering research paradigm, cascaded frameworks \cite{E2E-DAST, MISP-SDR-Championship, Integration-SSDR} first utilize a speaker diarization module to identify speaker turns with the corresponding temporal boundaries, followed by a speech recognizer for independent transcriptions. Despite modularity and practical efficiency, cascaded pipelines are inevitably mired in error propagation, resolution mismatch (between speaker and semantic features), and decoupled boundary modeling. As an alternative, speaker-attributed ASR models seek to jointly address the tasks of speaker attribution and speech recognition. These models typically hinge on a speech recognizer to jointly generate transcriptions and speaker labels by augmenting the ASR decoder with speaker-discriminative representations. Instead of pinpointing precise temporal boundaries, speaker-attributed ASR models typically embed special speaker tokens (e.g., \texttt{<SPK-1>,\dots,<SPK-$N$>}) into the transcript, limited by the coarse granularity of token-level predictions.
Recently, the advent of large language models (LLMs) has catalyzed the development of unified SLM systems, simplifying the tasks of sequential labeling and speech-to-text alignment via next-word prediction. SLM-based SDR systems leverage the reasoning capabilities of LLMs to jointly predict timestamps, speaker labels, and transcripts, conditioned on representations extracted from single- or multi-stream encoders (e.g., semantic, speaker, and silence encoders). \cite{JEDIS-LLM, TagSpeech, SpeakerLM, Vibevoice, MOSS-Transcribe}.

\begin{figure}[t]
    \centering
    \includegraphics[width=0.905\linewidth]{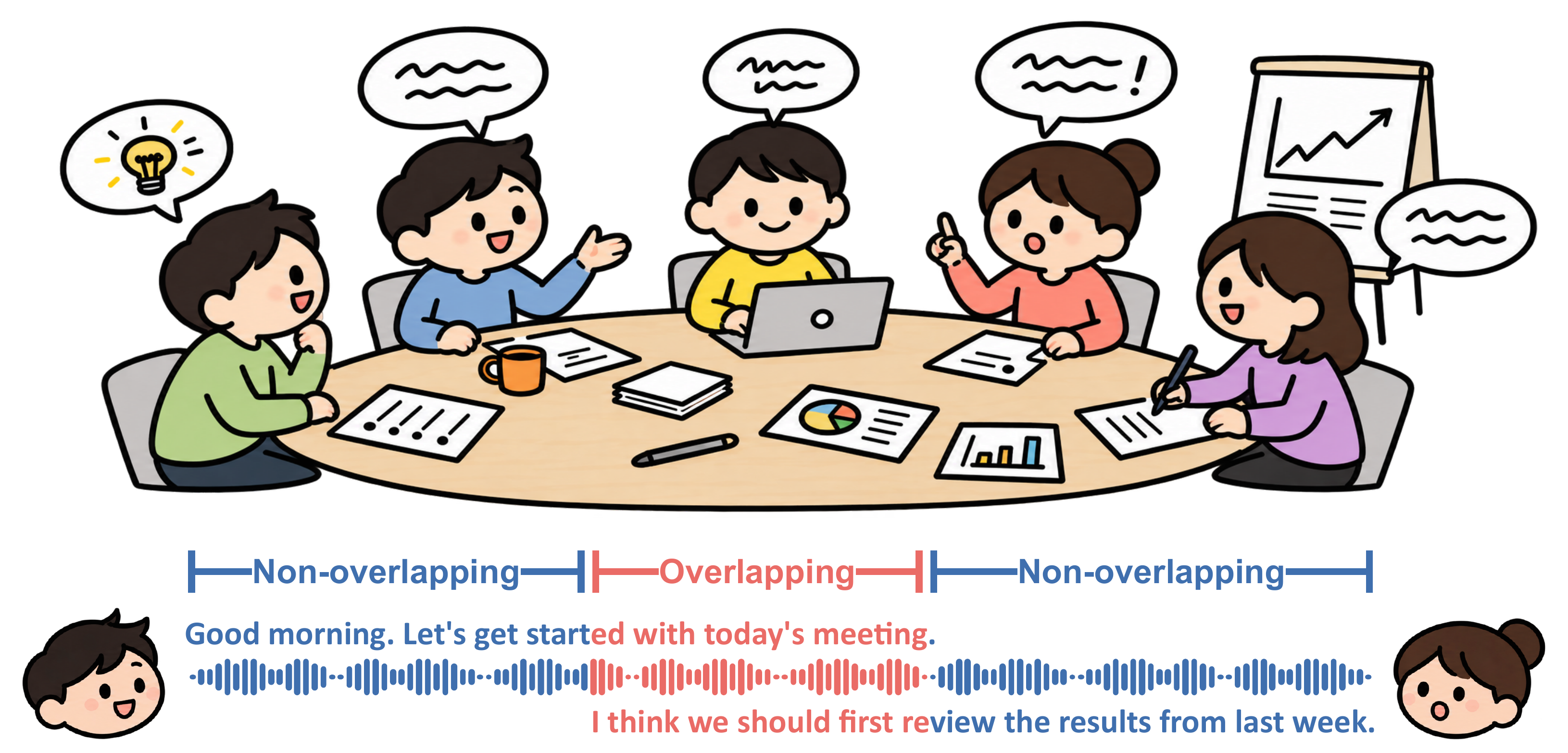}
    \caption{
        An illustration of conversational interaction, where non-overlapping and overlapping speech between two speakers poses challenges to existing speaker diarization and recognition models.
    }
    \label{fig:intro}
\end{figure}

Despite their decent performance, existing SLM-based SDR models struggle to accurately transcribe speech and localize time boundaries in overlapping regions, an issue that remains relatively underexplored in SDR \cite{Error-Analysis-2012}, as shown in the Figure \ref{fig:intro}.
For instance, a recent study \cite{Indic-DiarBench} demonstrates that the overlap ratio is closely correlated with the error rates of both diarization and transcription in multi-speaker scenarios. Concurrently, an in-depth analysis reveals the striking finding that overlapped speech constitutes only 32\% of the total audio duration, yet contributes to the vast majority of system errors in SDR (nearly 90\%) \cite{Error-Analysis-2026}.
Recognizing such challenges, this paper proposes RAPTORS (\textbf{R}obust \textbf{A}coustic \textbf{P}rompting for \textbf{T}emporal \textbf{O}verlap-aware \textbf{R}ecognition with \textbf{S}LMs), a lightweight yet effective framework that augments SLM-based SDR systems with explicit overlap acoustic cues. To seamlessly work in conjunction with any off-the-shelf overlapping speech detector, we introduce an overlap event vector that adapts the speech representations of overlapped regions, strengthening the corresponding audio patterns regardless of the choice of detector. Furthermore, to bolster robustness against acoustic variations, we introduce a perturbation training strategy on overlapped speech segments. We perturb temporal boundaries and randomly mask acoustic features within overlapped regions to simulate potential detector errors. A series of experiments on two benchmark speech corpora (viz., AMI-SDM and AliMeeting) with overlap speech detectors across diverse performance levels demonstrates the efficacy and superiority of RAPTORS over several cutting-edge baselines. To our knowledge, RAPTORS represents the first effort to explicitly integrate overlap acoustic cues into SLM-based SDR systems, achieving significant diarization error reductions from 18.20\% to 16.22\% on AMI-SDM and from 16.90\% to 14.91\% on AliMeeting, respectively.

\section{Related Work}
In this section, we briefly review overlap-aware diarization and serialized output training to facilitate the presentation of our method.\\
\textbf{Overlap-aware diarization.} Overlap-aware diarization jointly tracks speaker activity and overlapping speech detection (OSD), broadly falling into cascaded pipelines \cite{pyannote-osd, dmsnet-osd}, end-to-end neural diarization (EEND) \cite{eend, eend-sa}, and powerset-based segmentation \cite{pyannote-powerset, diarizen}. In cascaded pipelines, an OSD module is employed to refine the outputs of diarization systems by injecting additional speaker labels within overlapped regions. Fueled by advanced training algorithms and increasing data resources, EEND formulates overlap-aware diarization as a sequential multi-label classification problem, effectively assigning multiple speaker labels to a single acoustic frame. Compared to EEND, powerset-based segmentation assigns a single class from an extended speaker label set to each acoustic frame, optimizing the model via a multinomial classification objective.
\\\textbf{Serialized output training.} Recently, serialized output training (SOT \cite{SOT}) emerged as a pivotal training regime for speaker-attributed ASR models and SLM-based SDR systems. By serializing audio annotations into a time-ordered token sequence with speaker tags and localized timestamps, these methods readily recast the SDR task as next-word prediction \cite{MT-LLM, MT-RNNT, SA-ASR-DiCoW}.

\section{Methods}

\begin{figure*}[htbp]
  \centering
  \includegraphics[width=\linewidth]{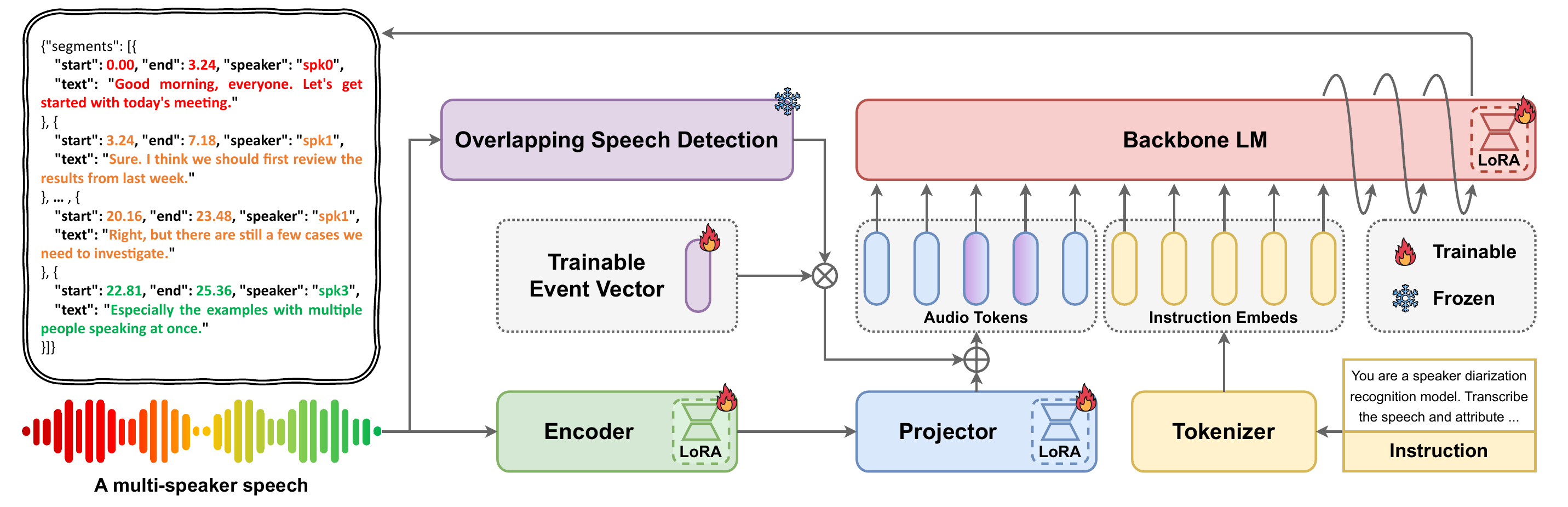}
  \caption{
    The proposed RAPTORS framework with an overlap event vector and an OSD module, where the OSD module can adopt any off-the-shelf detector and structured output transcriptions follow the SOT format.}
  \label{fig:architecture}
\end{figure*}

\subsection{Problem Formulation}
Our goal is to improve SDR performance in overlapping speech scenarios.
Given a raw input waveform $\bm{X}$ and a structured sequence $\bm{Y} = (y_1, y_2, \dots, y_L)$ that includes speaker labels, timestamps, and transcripts, the model is trained to map $\bm{X}$ to $\bm{Y}$.
While current SDR systems built on SLMs have shown strong performance, they still exhibit substantially higher error rates under overlapping speech conditions than non-overlapping ones.
As illustrated in Figure \ref{fig:architecture}, to mitigate this performance gap, we introduce an overlap event vector designed to explicitly strengthen the signal associated with overlapping speech segments, thereby improving the model’s performance in these regions and reducing the error disparity between overlapping and non-overlapping speech.

\subsection{Overlap Event Vector}
To enhance model robustness in overlapping speech, we propose an overlap event vector, defined as a trainable embedding $\bm{e}_{ov} \in \mathbb{R}^{D_{\text{LLM}}}$, where $D_{\text{LLM}}$ is the embedding dimension of the backbone LM.
This vector serves as an explicit conditioning signal for audio tokens within overlapping regions, enabling the model to effectively distinguish overlapping from non-overlapping speech and learn overlap-specific representations.
Subsequently, the raw waveform $\bm{X}$ is first processed by an audio encoder and a projector to align it with the latent space of the LLM, yielding the aligned feature sequence $\bm{H} = (\bm{h}_1, \bm{h}_2, \dots, \bm{h}_{L'}) \in \mathbb{R}^{L' \times D_{\text{LLM}}}$, where $\bm{h}_i$ denotes the $i$-th projected audio token, and $L'$ is the total sequence length.
To accurately incorporate the overlap event vector, we employ a binary overlap mask $\bm{M} = (m_1, m_2, \dots, m_{L'}) \in \{0, 1\}^{L'}$ to control when it is inserted into the audio tokens, where $m_i = 1$ indicates that the $i$-th audio token is overlapping region, and $m_i = 0$ otherwise.
Finally, the overlap event vector is integrated into the audio tokens to enhance the representations within overlapping regions via:
\begin{equation}
  \bm{\hat{h}}_i = \bm{h}_{i} + m_{i} \bm{e}_{ov}, \quad \text{for } i = 1, 2, \dots, L',
  \label{equation:overlap_injection}
\end{equation}
where $\bm{\hat{H}} = (\bm{\hat{h}}_1, \bm{\hat{h}}_2, \dots, \bm{\hat{h}}_{L'})$ represents the enhanced audio token sequence.

\subsection{Overlap Mask and Data Perturbation}
During training, we compute $\bm{N}=(n_1, n_2, \dots, n_{L'})$ from the oracle timestamped speaker annotations, where $n_i$ denotes the number of active speakers in the $i$-th audio token.
The overlap mask $\bm{M}$ is obtained by thresholding the active-speaker count:
\begin{align}
  m_i =
  \begin{cases}
    1, & \text{if } n_i \geq 2,\\
    0, & \text{otherwise}.
  \end{cases}
  \label{equation:overlap-mask}
\end{align}
Because the overlap mask is derived from oracle annotations during training, we perturb it to prevent the model from relying on perfectly accurate overlap cues and to improve robustness to temporal and detection errors.
Specifically, we generate a perturbed training mask $\widetilde{\bm{M}}$ by applying three augmentations: (i) shifting each overlap span by up to $J$ audio tokens, (ii) dropping each span with probability $p_{\mathrm{drop}}$, and (iii) injecting up to $K$ false-positive spans with empirically sampled durations at a probability of $p_{\mathrm{fp}}$.
At inference time, the overlap mask is obtained either directly from an OSD system or by marking audio tokens with at least two estimated active speakers from a speaker diarization system.

\begin{table*}[htbp]
    \caption{Performance comparison of our RAPTORS and competitive baselines on AMI-SDM and AliMeeting. All metrics are reported in percentage (\%). WER/cpWER are reported on AMI-SDM, while Character Error Rate (CER)/cpCER are evaluated on AliMeeting.}
    \label{tab:Main}
    \centering
    \resizebox{\textwidth}{!}{
      \begin{tabular}{lccccccccccc}

      \toprule
      \multicolumn{1}{c}{\multirow{2}{*}{\textbf{Method}}} &
      \multicolumn{5}{c|}{\textbf{AMI-SDM}} &
      \multicolumn{5}{c}{\textbf{AliMeeting}} \\
      \cmidrule{2-11}
      &
      \textbf{DER($\downarrow$)} & \textbf{WER($\downarrow$)} & \textbf{cpWER($\downarrow$)} & \textbf{\dcp($\downarrow$)} & \multicolumn{1}{c|}{\textbf{SCA($\uparrow$)}}
      &
      \textbf{DER($\downarrow$)} & \textbf{CER($\downarrow$)} & \textbf{cpCER($\downarrow$)} & \textbf{\dcp($\downarrow$)} & \textbf{SCA($\uparrow$)} \\
      \midrule

      \multicolumn{11}{l}{\textbf{Baselines}} \\
      Pyannote + Whisper-large &
      23.05 & 35.95 & 43.57 & \textbf{7.62} & \multicolumn{1}{c|}{51.43} &
      26.13 & 39.55 & 46.56 & \textbf{7.01} & 60.68 \\
      TagSpeech \cite{TagSpeech} &
      24.84 & 31.62 & 42.55 & 10.93 & \multicolumn{1}{c|}{70.01} &
      22.13 & 25.42 & 33.84 &  8.42 & 81.63 \\
      Qwen2.5-Omni-7B \cite{Qwen-omni} &
      34.71 & 32.25 & 49.86 & 17.61 & \multicolumn{1}{c|}{60.06} &
      37.42 & 24.44 & 41.23 & 16.79 & 71.12 \\
       + Supervised fine-tuning &
      18.20 & \underline{23.56} & 35.72 & 12.16 & \multicolumn{1}{c|}{73.40} &
      16.90 & 21.03 & 29.05 &  8.02 & 84.12 \\
      \midrule

      \multicolumn{11}{l}{\textbf{RAPTORS (Ours)}} \\
      w/o OSD &
      17.90 & \textbf{23.43} & 35.47 & 12.04 & \multicolumn{1}{c|}{70.26} &
      15.75 & 20.26 & 27.94 & 7.68 & 81.36 \\
      w/ Pyannote &
      17.22 & 23.80 & 34.93 & 11.13 & \multicolumn{1}{c|}{72.61} &
      17.90 & 22.00 & 29.75 &  7.75 & 79.65 \\
      w/ DiariZen &
      \underline{16.22} & 23.72 & \underline{34.23} & 10.51 & \multicolumn{1}{c|}{\underline{74.47}} &
      \underline{14.91} & \underline{20.21} & \underline{27.65} &  \underline{7.43} & \underline{84.99} \\
      w/ Oracle OSD &
      \textbf{14.58} & 23.90 & \textbf{34.05} & \underline{10.15} & \multicolumn{1}{c|}{\textbf{79.86}} &
      \textbf{12.84} & \textbf{19.52} & \textbf{27.20} &  7.68 & \textbf{88.99} \\
      \bottomrule
    \end{tabular}
    }
\end{table*}

\section{Experiments}
\subsection{Datasets}
We evaluate our proposed method on two multi-speaker meeting benchmarks: AMI \cite{ami_corpus} and AliMeeting \cite{alimeeting_corpus}. 
For AMI, we use the single distant microphone (SDM) subset, while for AliMeeting, we use the far-field recordings and select the first channel of the 8-channel microphone array.
Models are trained and evaluated independently on each dataset. 
Following prior work \cite{TagSpeech}, we use the Lhotse toolkit\footnote{https://github.com/lhotse-speech/lhotse} to construct the training and evaluation data, where overlapping speech accounts for 11.3\%--14.7\% of the total speech duration across splits in AMI-SDM and 12.8\%--18.8\% in AliMeeting.

\subsection{Evaluation Metrics}
For evaluation, we employ diarization error rate (DER), word error rate (WER), concatenated minimum-permutation WER (cpWER), and speaker-count accuracy (SCA) as our evaluation metrics.
We additionally report \dcp, the gap between WER and cpWER as an indicator of errors attributable to incorrect speaker assignment.
DER comprises missed detection (Miss), false alarm (FA), and speaker confusion (Conf).
In overlapping speech, Miss and FA denote undetected reference speaker and unmatched hypothesized activity, respectively.
%

\subsection{Implementation Details}
Our overlap-aware framework, RAPTORS, incorporates an overlap event vector and adopts Qwen2.5-Omni-7B\footnote{https://huggingface.co/Qwen/Qwen2.5-Omni-7B} as its backbone model.
We quantize the LM to 4-bit NF4 and apply LoRA with rank 16 to the audio encoder, projector, and LM, while keeping the remaining parameters frozen.
The model is fine-tuned for 10 epochs using autoregressive cross-entropy loss and AdamW with learning rate of 1e-4.
For mask perturbation, we set $J=\text{1}$, $p_{\mathrm{drop}}=\text{0.15}$, $K=\text{1}$, and $p_{\mathrm{fp}}=\text{0.15}$.

\begin{figure}[t]
  \centering
  \includegraphics[width=\linewidth]{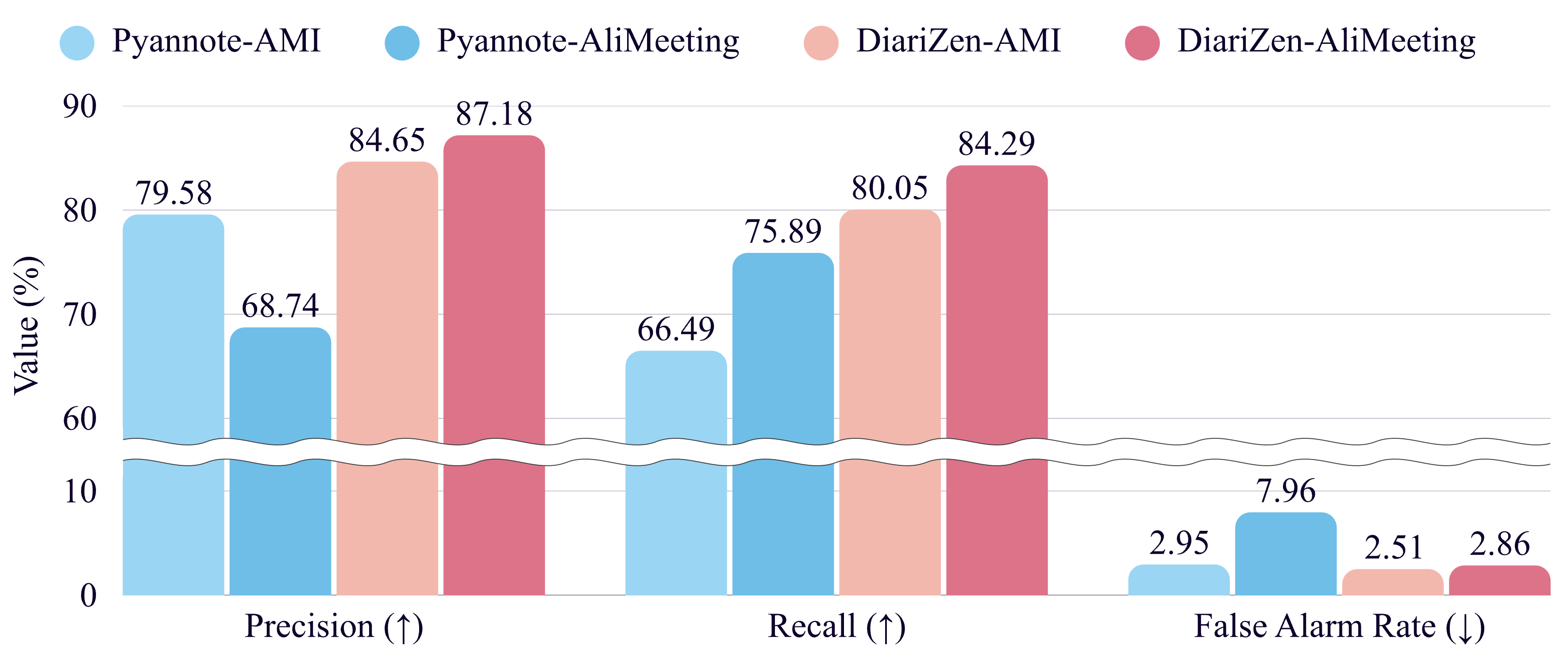}
  \caption{
    The OSD performance of Pyannote and DiariZen. The overlap thresholds are independently tuned on the corresponding development sets to maximize the F1-score.
  }
  \label{fig:osd}
\end{figure}

During inference, we use Pyannote\footnote{https://huggingface.co/pyannote/segmentation-3.0} and DiariZen\footnote{https://huggingface.co/BUT-FIT/diarizen-wavlm-large-s80-md-v2} to detect overlapping speech.
Pyannote directly produces frame-level overlap scores, whereas for DiariZen, we sum the probabilities of powerset classes corresponding to two or more active speakers.
The predicted regions are then mapped to the corresponding audio token positions to construct the overlap mask.
For each system and dataset, the overlap-score threshold is independently tuned on the development set to maximize F1-score, as shown in Fig.~\ref{fig:osd}.
All experiments are conducted on a single 24GB RTX 3090 GPU.

\section{Results}
\subsection{Overall SDR Performance}
Table~\ref{tab:Main} compares RAPTORS with the baselines under different OSD conditions.
Even without external OSD at inference, RAPTORS slightly improves nearly all metrics except SCA over the supervised fine-tuning (SFT) baseline, showing that overlap-aware training preserves overall SDR capability without introducing dependence on external OSD cues.
When external overlap cues are provided, the gains of RAPTORS depend on the quality of the OSD system.
With DiariZen, RAPTORS consistently improves DER, cpWER, and SCA on both datasets while maintaining comparable WER, indicating that reliable overlap cues mainly strengthen speaker-related performance without sacrificing transcription accuracy.
In contrast, Pyannote provides only modest gains on AMI-SDM and degrades on AliMeeting due to higher FA rate.
With oracle OSD, RAPTORS achieves the strongest performance, further reducing DER to 14.58\% on AMI-SDM and 12.84\% on AliMeeting, indicating additional headroom from more accurate overlap detection.

\begin{table*}[htbp]
    \caption{DERs (\%) across different overlap-ratio ranges on AMI-SDM and AliMeeting. Values in parentheses denote relative reductions with respect to the supervised fine-tuning baseline. RAPTORS consistently reduces DER across all overlap-ratio ranges.}
    \label{tab:Overlap-Ratio-DER}
    \centering
    \resizebox{\textwidth}{!}{
    \begin{tabular}{lccccccccccccc}

        \toprule
        \multicolumn{1}{c}{\multirow{2}{*}{\textbf{Method}}} &
        \multicolumn{6}{c|}{\textbf{AMI-SDM}} &
        \multicolumn{6}{c}{\textbf{AliMeeting}} \\
        \cmidrule{2-13}
        &
        \textbf{0} & \textbf{(0, 5]} & \textbf{(5, 10]} & \textbf{(10, 25]} & \textbf{(25, 50]} & \multicolumn{1}{c|}{\textbf{$>$50}}
        &
        \textbf{0} & \textbf{(0, 5]} & \textbf{(5, 10]} & \textbf{(10, 25]} & \textbf{(25, 50]} & \textbf{$>$50} \\
        \midrule
        
        \multicolumn{13}{l}{\textbf{Qwen2.5-Omni-7B}} \\
        + Supervised fine-tuning &
        0.84 & 4.72 & 12.72 & 23.37 & 35.34 & \multicolumn{1}{c|}{39.11} &
        0.48 & 4.29 &  7.46 & 15.55 & 29.50 & 32.76 \\
        \midrule
        
        \multicolumn{13}{l}{\textbf{RAPTORS (Ours)}} \\
        w/ DiariZen &
        \makecell{\underline{0.72} \\ (-13.6\%)} &
        \makecell{\underline{4.54} \\ (-3.7\%)} &
        \makecell{\underline{10.83} \\ (-14.9\%)} &
        \makecell{\underline{21.64} \\ (-7.4\%)} &
        \makecell{\underline{30.80} \\ (-12.8\%)} &
        \multicolumn{1}{c|}{\makecell{\underline{35.64} \\ (-8.9\%)}} &
        \makecell{\underline{0.40} \\ (-17.1\%)} &
        \makecell{\underline{3.19} \\ (-25.7\%)} &
        \makecell{\underline{6.38} \\ (-14.5\%)} &
        \makecell{\underline{15.33} \\ (-1.4\%)} &
        \makecell{\underline{28.35} \\ (-3.9\%)} &
        \makecell{\underline{31.87} \\ (-2.7\%)} \\
        w/ Oracle OSD &
        \makecell{\textbf{0.40} \\ (-52.7\%)} &
        \makecell{\textbf{3.59} \\ (-23.8\%)} &
        \makecell{\textbf{9.08} \\ (-28.6\%)} &
        \makecell{\textbf{18.84} \\ (-19.4\%)} &
        \makecell{\textbf{27.63} \\ (-21.8\%)} &
        \multicolumn{1}{c|}{\makecell{\textbf{31.15} \\ (-20.3\%)}} &
        \makecell{\textbf{0.25} \\ (-48.3\%)} &
        \makecell{\textbf{2.71} \\ (-36.7\%)} &
        \makecell{\textbf{4.39} \\ (-41.2\%)} &
        \makecell{\textbf{12.51} \\ (-19.6\%)} &
        \makecell{\textbf{25.61} \\ (-13.2\%)} &
        \makecell{\textbf{27.07} \\ (-17.4\%)} \\
        
        \bottomrule
    \end{tabular}
    }
\end{table*}
\begin{figure*}[t]
    \centering
    \begin{minipage}[t]{0.635\textwidth}
        \vspace{0pt}
        \centering
        \includegraphics[width=\textwidth]{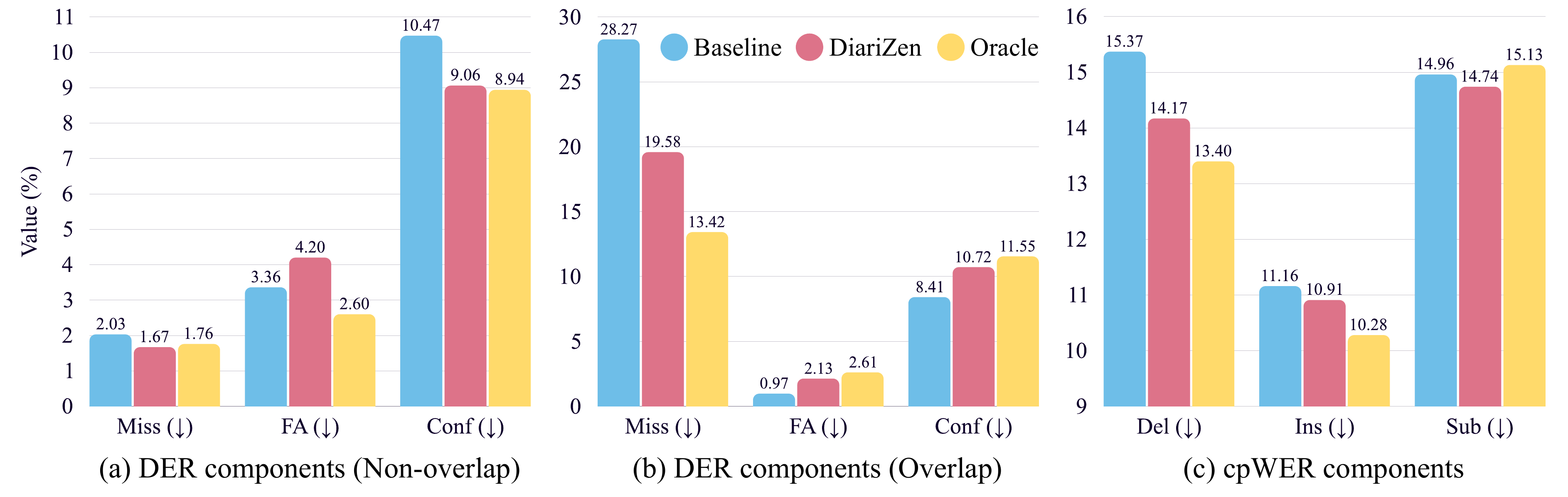}
        \caption{Error decomposition on AMI-SDM clips containing overlapping speech. (a) DER components in non-overlapping regions, (b) DER components in overlapping regions, and (c) cpWER components. Baseline denotes the Qwen2.5-Omni-7B with SFT.}
        \label{fig:Error-Analysis}
    \end{minipage}
    \hfill
    \begin{minipage}[t]{0.355\textwidth}
        \vspace{0pt}
        \centering
        \captionof{table}{DERs (\%) on non-overlapping and overlapping speech regions of AMI-SDM.}
        \label{tab:Overlap-DER}
        \resizebox{\linewidth}{!}{
        \begin{tabular}{lcc}

        \toprule
        \multicolumn{1}{c}{\multirow{2}{*}{\textbf{Methods}}} &
        \multicolumn{2}{c}{\textbf{AMI-SDM}} \\
        \cmidrule{2-3}

        & \textbf{Non-overlap} & \textbf{Overlap} \\
        \midrule

        \textbf{Baselines} & & \\
        Pyannote + Whisper-large & \textbf{5.77} & 54.80 \\
        TagSpeech \cite{TagSpeech} & 15.93 & 46.20 \\
        \midrule

        \textbf{Qwen2.5-Omni-7B} & & \\
        + Supervised fine-tune & 11.06 & 37.65 \\
        \midrule

        \textbf{RAPTORS (Ours)} & & \\
        w/ DiariZen & 10.40 & \underline{32.43} \\
        w/ Oracle OSD & \underline{9.18} & \textbf{27.59} \\
        \bottomrule

        \end{tabular}
        }
    \end{minipage}
\end{figure*}

\subsection{Overlap-Aware Analysis}
As shown in Table~\ref{tab:Overlap-Ratio-DER}, while the SFT baseline DER degrades markedly with higher clip-level overlap ratios on both datasets, RAPTORS with DiariZen consistently outperforms it across all ranges.
Oracle OSD brings further gains, demonstrating that RAPTORS remains effective across different overlap conditions, including zero- and low-overlap ratio scenarios.
Furthermore, we separately evaluate non-overlapping and overlapping temporal regions in Table~\ref{tab:Overlap-DER}.
RAPTORS significantly outperforms strong baselines in overlapping speech, while still achieving modest gains on non-overlapping speech compared to the SFT baseline.
Together, these results demonstrate that RAPTORS effectively improves diarization performance in overlapping speech while preserving its performance in non-overlapping regions.

Figure~\ref{fig:Error-Analysis} further decomposes the DER and cpWER errors on clips containing overlapping speech, with DER separately analyzed over non-overlapping and overlapping regions.
In non-overlapping regions, RAPTORS slightly reduces Miss and Conf compared with the SFT baseline, while the use of DiariZen introduces a modest increase in FA, which may reflect false-positive overlap cues applied to non-overlapping speech.
In overlapping regions, RAPTORS substantially reduces Miss, indicating that explicit overlap conditioning helps recover concurrently active speakers that would otherwise be missed.
A corresponding trend is observed in the cpWER decomposition, where deletion errors (Del) are reduced.
These results suggest that the main benefit of RAPTORS comes from recovering speech activity that is otherwise missed under overlap, improving both diarization and speaker-attributed transcription.

\section{Conclusion}
In this paper, we proposed RAPTORS, an overlap-aware framework for speaker diarization and recognition (SDR).
RAPTORS introduces an overlap event vector to explicitly incorporate overlapping-speech cues into audio representations, together with overlap-mask perturbation for robust training.
Experiments on AMI-SDM and AliMeeting demonstrate consistent improvements in diarization, speaker attribution, and speaker-count estimation, while maintaining comparable transcription accuracy.
RAPTORS also preserves its overall SDR capability without external OSD cues at inference, while increasingly reliable overlap cues provide further performance gains.
Fine-grained analysis shows that these gains are concentrated in overlapping regions, primarily through reductions in missed speaker and deletion errors, demonstrating the effectiveness of explicit overlap conditioning for SLM-based SDR.

\section{Generative AI Use Disclosure}
ChatGPT was used to refine the wording clarity and assist in creating the Figure 1 for conceptual illustration. The authors reviewed and edited all content and take full responsibility for this work.

\bibliographystyle{IEEEbib}
\bibliography{strings,refs}

\end{document}